\documentclass[12pt,a4paper]{article}
\usepackage[margin=1.05in]{geometry}
\usepackage{graphicx}
\usepackage{amsmath,amssymb,amsthm}
\usepackage[colorlinks=true,linkcolor=blue,citecolor=blue,urlcolor=blue]{hyperref}
\usepackage{xcolor}
\newcommand{\newcol}{}
\newcommand{\new}[1]{{\newcol #1}}
\newcommand{\dd}{\mathrm{d}}
\newcommand{\ads}{\mathrm{AdS}}

\title{An Einstein--Rosen bridge in the holographic dual\\of a spherically expanding fluid}
\author{Neven Bili\'c\thanks{bilic@irb.hr}\hphantom{\textsuperscript{$\ast$}}$^{1}$ and Dijana Tolic$^{2}$\\[6pt]
{\small $^{1}$Division of Theoretical Physics,}\\
{\small $^{2}$Laboratory for Machine Learning and Knowledge Representations,}\\
{\small Rudjer Bo\v{s}kovi\'c Institute, Zagreb, Croatia}}
\date{\today}

\begin{document}
\maketitle

\begin{abstract}
\noindent
The asymptotically $\ads_5$ bulk dual to a spherically expanding conformal fluid
is shown to be a two-sided
geometry. The Fefferman--Graham coordinate $z$ covers two
isometric asymptotic regions joined at a regular throat. The trapping horizons 
 sit at the hypersurface of constant variable $v = z/\tau$ satisfying
 an exactly solvable algebraic condition, and form an
inversion pair about the throat.  The bulk metric enjoys the property of self-similarity
 which makes every constant-$v$
surface have proper-time-independent transverse area. As a consequence of self-similarity, event and apparent horizons coincide. We calculate the surface gravity and associated temperature at the horizon. In addition, we calculate the entanglement entropy proportional to the area of an extremal surface near the $\ads_5$ boundary.
\end{abstract}

\section{Introduction}
\label{introduction}
The asymptotically $\ads_5$ geometry dual to
a boundary conformal fluid undergoing spherically symmetric, boost-invariant Bjorken expansion,
is obtained in closed form in Refs.\ \cite{KLT,BDT}. The bulk metric is exactly invariant under the inversion $z \to z_*^2/z$ about
the hypersurface $z=z_* \equiv \tau k^{-1/4}$, where $k$ is a dimensionless constant related to the energy density of the boundary fluid.   The Fefferman--Graham coordinate $z$ covers two
isometric asymptotic regions joined at a regular throat. Hence,  the bulk geometry possesses the structure of an Einstein-Rosen bridge \cite{ER} between
two identical asymptotic $\ads_5$ spaces, connected at a regular hypersurface.

 We show that the surface
of constant $v = z/\tau$
 satisfying
$k^2v^8 - kv^6 - 2kv^4 - v^2 + 1 = 0$  forms a \new{trapping horizon}. 
The above algebraic equation is exactly solvable, yielding two solutions astride the throat. 
Event and apparent horizons coincide, both being
scale-invariant subspaces. This is a consequence of the self-similarity
$(\tau,z)\to(\lambda\tau,\lambda z)$ for any
positive $\lambda$ that renders the solution intact, and it distinguishes
the geometry from the conformal soliton flow of Figueras, Hubeny, Rangamani and Ross \cite{FHRR},
where the two horizons are distinct. The above self-similarity makes every constant-$v$
surface have proper-time-independent transverse area, so the constancy of horizon area ---
equivalently the conservation of entropy in ideal Bjorken flow --- is kinematical
rather than dynamical here.

In addition, we study  the entanglement entropy of a subregion of the asymptotic $\ads_5$ 
boundary. Following Ryu and Takayanagi \cite{RT,RT2} we explore the 
entropy-area relation that arises in the context of AdS/CFT duality. 
According to AdS/CFT, the entanglement entropy, being basically tied to the gravity in the bulk, reflects fundamental features of the boundary gauge theory. We compute the area of an extremal surface analytically in the limit of small $k$ and 
numerically\footnote {Code for numerical calculations is available at
\url{https://github.com/singularity4/er-bridge}}
 for arbitrary $k$. 

The remainder of the paper is organised as follows. In Section \ref{two-sided}, we present the essentials of our  
Einstein-Rosen bridge geometry. In Section \ref{sec:hor} we derive the expressions for outgoing and ingoing null expansion and the location of the trapping horizons.  In the next section, Section \ref{sec:global}, we calculate the surface gravity
associated with the two event horizons. We devote Section \ref{sec:ee} to studying the entanglement entropy of the asymptotic $\ads_5$ 
boundary. Our conclusions are presented in Section \ref{discussion}.
\section{Two-sided geometry}
\label{two-sided}
Imposing spherical boost invariance on the boundary of the five-dimensional bulk in Fefferman--Graham coordinates \cite{dHSS} reduces Einstein's
equations with negative cosmological constant $\Lambda = -6/\ell^2$,
\begin{equation}
R_{\mu\nu}-\left(\frac{1}{2}R-\frac{6}{\ell^2}\right)g_{\mu\nu}=0, \qquad \mu,\nu=0,1,2,3,4,
  \label{eq001}
\end{equation}
  to two ordinary differential equations in the single
scaling variable $v = z/\tau$, with the exact solution \cite{BDT}
\begin{equation}
  \dd s^2 = \frac{\ell^2}{z^2}\left[
    \frac{\left(1 - k z^4/\tau^4\right)^2}{1 + k z^4/\tau^4}\,\dd\tau^2
    - \left(1 + k z^4/\tau^4\right)\tau^2\left(\dd y^2 + \sinh^2\! y\, \dd\Omega^2\right)
    - \dd z^2 \right],
  \label{eq:bulk}
\end{equation}
where $y$ is the radial rapidity, $\tau$ the proper time, and
$\ell$ the $\ads_5$ curvature radius.
The  constant
$k = 4\pi G_5 c_0^4 / 3\ell^3$ is dimensionless, where $G_5$ is the five-dimensional gravitational constant and 
 $c_0$ is a dimensionless constant of order 1
related to the energy density of the
boundary fluid as \cite{BDT} (see also related \new{earlier} works \cite{BT2012,BT2013a,BT2013b}\new{)}
\begin{equation}
 \rho=(c_0/\tau)^4 .
\label{eq021}
\end{equation}
The metric \eqref{eq:bulk} is a special case of a more general solution derived by Apostolopoulos,
Siopsis, and Tetradis \cite{AST,tetradis} with an arbitrary FRW cosmology at the boundary.
The constant  $c_0$ may be fixed from
the phenomenology of high energy collisions. 
For example, with 
a typical value of
$\rho=1$  GeVfm$^{-3} \approx 5$ fm$^{-4}$ at  $\tau\approx 5$ fm,
we find
$c_0=7.5$.

 Unlike the longitudinal-Bjorken solutions of Janik and Peschanski
\cite{JP,JP2}, which hold only asymptotically as $\tau\to\infty$, the solution \eqref{eq:bulk} is exact at
all $\tau$.
Another remarkable property of the solution (\ref{eq:bulk}) is that the induced metric on each
$z$-slice, including the boundaries at $z=0$ and $z=\infty$, is equivalent to the Milne metric.

The metric \eqref{eq:bulk} describes a dynamical black hole with a naive
horizon 
\begin{equation}
  z_*(\tau) = \tau\,k^{-1/4},
  \label{eq:horizon}
\end{equation}
receding into the bulk at constant coordinate velocity $k^{-1/4}$. \new{As shown in Sec.\ \ref{trapping},} the true event horizon is
not located at $z_*$.

Consider the inversion
\begin{equation}
  z \;\longmapsto\; \tilde z = \frac{z_*^2}{z} = \frac{\tau^2}{\sqrt{k}\,z}
  \label{eq:inv}
\end{equation}
at fixed $\tau$. Substituting \eqref{eq:inv} into \eqref{eq:bulk}, and including the
Jacobian $\dd\tilde z = -(z_*^2/z^2)\,\dd z$ in the $\dd z^2$ term, 
the metric transforms as  $g_{\mu\nu}\rightarrow \tilde{g}_{\mu\nu}$ with every metric
component returning to itself exactly:
\begin{equation}
  \tilde{g}_{00} = g_{00}, \qquad
\tilde{g}_{44}\dd\tilde{z}^2 =g_{44}\dd z^2, \qquad
  \tilde{g}_{ii} = g_{ii}, \quad i=1,2,3
  \end{equation}
The solution is therefore invariant under \eqref{eq:inv}, which exchanges the regions
$0 < z < z_*$ and $z_* < z < \infty$. These are isometric copies of one another, and the
coordinate $z$ does not terminate at the horizon: it passes through and returns to a second
asymptotic region.
The transverse metric coefficient behaves as
\begin{equation}
  g_{\rm tr} \;\to\; \frac{\ell^2\tau^2}{z^2} \quad (z\to 0),
  \qquad
  g_{\rm tr} \;\to\; \frac{\ell^2 k}{\tau^2}\,z^2 \quad (z\to\infty),
\end{equation}
diverging at both asymptotic ends, with the ratio $g_{\rm tr}/g_{00} \to \tau^2$ in each limit, as
required by \eqref{eq:inv}.
The structure is that of an Einstein--Rosen bridge \cite{ER}
(for a modern review, see, e.g., \cite{lobo})
familiar from the isotropic form of the Schwarzschild solution. 
The Einstein-Rosen bridge is generally non-traversable because, in the standard Schwarzschild/GR interpretation, 
the throat is hidden by horizons, so a traveler cannot pass from one side to the other in finite physical time \cite{guendelman,jusufi}. However, there are contrary claims \cite{poplawski,koiran}. \new{As shown in Sec.\ \ref{sec:global},} in our geometric structure the throat is hidden by two horizons and therefore non-traversable.

\begin{figure}[t]
  \centering
  {\small\makebox[0.676\textwidth]{\new{(a)}}\makebox[0.236\textwidth]{\new{(b)}}\makebox[0.088\textwidth]{}}\\[-2pt]
  \includegraphics[width=\textwidth,trim=0 0 0 20.63,clip]{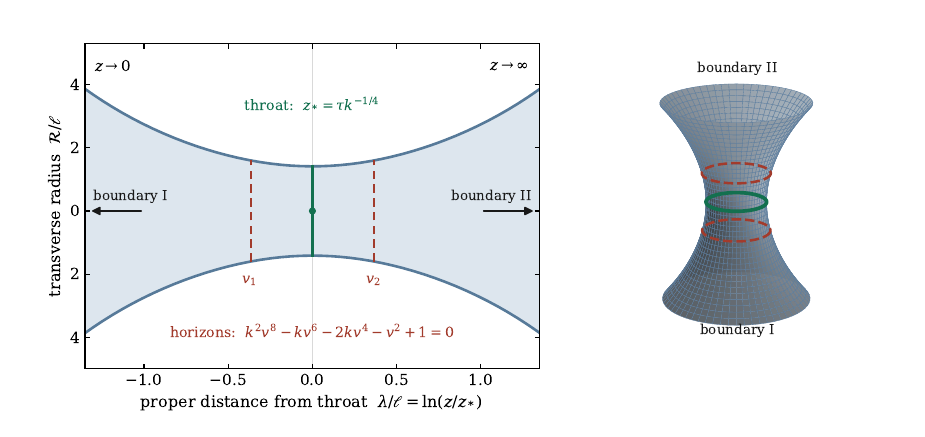}
  \caption{The Einstein--Rosen bridge of \eqref{eq:bulk}, drawn at $k=1$ (so
  $z_*=\tau$). \textbf{(a)} Transverse radius \eqref{eq:profile} against proper distance
  $\lambda$ from the throat; the profile is even in $\lambda$, which is the inversion
  symmetry \eqref{eq:inv}. Green: the throat $z_*$.
  Red dashed: the two trapping horizons $v_1,v_2$ of \eqref{eq:hcond}, an exact inversion
  pair about the throat, here at $\lambda/\ell=\pm0.3664$. \textbf{(b)} The same profile as
  a surface of revolution. The two asymptotic regions are at infinite proper distance and
  the throat radius $\sqrt{2}\,\ell\,k^{1/4}$ is independent of $\tau$.}
  \label{fig:bridge}
\end{figure}

The bridge takes a particularly simple form in proper radial distance. At fixed $\tau$ and
fixed angles the radial line element is $\ell\,\dd z/z$, so the quantity
\begin{equation}
  \lambda = \ell\ln\!\left(z/z_*\right)
\label{eq024}
\end{equation}
measures proper distance from $z_*$, with $\lambda\to\mp\infty$ at the two boundaries.
Writing the transverse radius $\mathcal{R} = \sqrt{g_{\rm tr}}$ in terms of $\lambda$, 
\begin{equation}
  \mathcal{R}(\lambda) = \ell\sqrt{\,2\sqrt{k}\,\cosh\!\left(2\lambda/\ell\right)} .
  \label{eq:profile}
\end{equation}
The inversion \eqref{eq:inv} corresponds to $\lambda\to-\lambda$, under which \eqref{eq:profile}
is manifestly even with the minimum $\mathcal{R}(0) = \sqrt{2}\,\ell\,k^{1/4}$ at the throat.
Both boundaries lie at infinite proper distance, as they must in an asymptotically
$\ads$ spacetime. The profile is shown in  Figure~\ref{fig:bridge}.
The profile is symmetric about $z_*$, as \eqref{eq:inv} requires, and attains its minimum
there. The surface $z = z_*$ is thus a genuine throat: the narrowest cross-section of the
bridge. Its transverse metric is
\begin{equation}
  \dd s^2\big|_{z=z_*} = 2\ell^2\sqrt{k}\,
  \left(\dd y^2 + \sinh^2\! y\,\dd\Omega^2\right),
  \label{eq:throat}
\end{equation}
that is, hyperbolic three-space $\mathbb{H}^3$ of curvature radius
$\sqrt{2}\,\ell\, k^{1/4}$.

It may be easily demonstrated that our bulk spacetime is free of curvature singularities \new{in the region covered by the Fefferman--Graham coordinates}. Clearly, the
Ricci scalar $R = 20$ is regular everywhere for any solution of the Einstein equations (\ref{eq001}). However, as noted in \cite{JP},
there is a potential
singularity of the Kretschmann scalar $ \mathfrak{R}^2\equiv R^{\mu\nu\rho\sigma}R_{\mu\nu\rho\sigma}$ on the hypersurface $z = \tau$. A straightforward calculation yields
\begin{equation}
  \mathfrak{R}^2 = 8\left[5 + \frac{144\,k^2z^8/\tau^8}{\left(1+kz^4/\tau^4\right)^4}\right],
  \label{eq:kretschmann}
\end{equation}
which stays between $40$ and $112$
throughout, so the geometry is regular \new{in this region}.


\paragraph{Remark 1} The transverse metric at the throat  \eqref{eq:throat} does not depend on $\tau$.
This is an exact statement, not a late-time approximation. The throat \eqref{eq:horizon}
recedes as $z_*\propto\tau$, and it does so at precisely the rate for which the explicit
$\tau^2$ in the transverse part of \eqref{eq:bulk} cancels against the conformal factor
$\ell^2/z^2$. 
The bridge joining the two copies retains exactly its initial width.

\section{Null expansions and the trapping horizons}
\label{sec:hor}

The surface $z=z_*$ is the throat, but it is not a horizon. 
The location of a horizon will be determined by the vanishing of one of the null expansions.

For the codimension-two surfaces of constant $(\tau,z)$ spanning a hyperbolic three-space $\mathbb{H}^3$, with metric
\begin{equation}
  \dd s^2 = \frac{\ell^2}{v^2} B
 \left(\dd y^2 + \sinh^2\! y\,\dd\Omega^2\right),
  \label{eq022}
\end{equation}
where
\begin{equation}
 v = z/\tau ,\qquad B=1+kv^4.
\label{eq027}
\end{equation}
The transverse volume density in units of $\ell^3$ is
\begin{equation}
  \mathcal{V}(v) = \frac{B^{3/2}}{v^3}.
\end{equation}
 The volume density
$\mathcal{V}(v)$  is a function of $v = z/\tau$ alone, so
\emph{every} constant-$v$ surface has $\tau$-independent area. The constancy
of  \eqref{eq:throat} is
therefore kinematical: it follows from the self-similarity that
reduced Einstein's equations to ordinary differential equations in $v$ \cite{BDT}.

Radial null geodesics obey $A\,\dd\tau^2 = \dd z^2$, 
where
\begin{equation}
A= \frac{\left(1 - k v^4\right)^2}{B}.
\label{eq011}
\end{equation}
In analogy to the Kruskal null coordinates in the Schwarzschild black hole, 
it is convenient to introduce null coordinates $U$ and $V$ defined by the transformation
\begin{equation}
\dd U= \frac{\ell}{z\sqrt{2Q}}\left(\sqrt{A}\dd\tau -\dd z \right),
\label{eq012}
\end{equation}
\begin{equation}
\dd V= \frac{\ell}{z\sqrt{2Q}}\left(\sqrt{A}\dd\tau +\dd z \right),
\label{eq017}
\end{equation}
where $Q=Q(\tau,z)$ is an arbitrary nonvanishing positive function. Then,  the metric (\ref{eq:bulk}) in new coordinates
\begin{equation}
  \dd s^2 = 2Q\dd U\dd V
        - B\frac{\ell^2}{v^2}\left(\dd y^2 + \sinh^2\! y\, \dd\Omega^2\right),
    \label{eq013}
\end{equation}
is no longer singular at the throat.
The radial outgoing and ingoing null geodesics are defined by $\dd U=0$ and $\dd V=0$, respectively.
The corresponding future-directed 
tangent null vectors are 
\begin{equation}
l_+^\mu  =g^{\mu\nu} \partial_\nu U =(  0, 1/Q, 0,0,0), \quad l_-^\mu  =g^{\mu\nu} \partial_\nu V=( 1/Q, 0, 0,0,0).
\label{eq014}
\end{equation}
Using the tangent null vectors, we define the expansion parameters 
 $\theta_+$ and $\theta_-$,
\begin{equation}
\theta_\pm=\nabla_\mu l_\pm^\mu  
\label{eq244}
\end{equation}
of outgoing and ingoing null geodesics,
respectively, which play key roles in the study of trapping horizons. 
From the definition (\ref{eq244}), it follows
\begin{equation}
\theta_+=\frac{\partial}{\partial V}  \ln \mathcal{V}, \qquad \theta_-=\frac{\partial}{\partial U}  \ln \mathcal{V}.
\label{eq015}
\end{equation}
The derivatives with respect to $U$ and $V$ in (\ref{eq015}) can be expressed in terms of 
derivatives with respect to $\tau$ and $z$:
\begin{equation}
\frac{\partial}{\partial V}  =\frac{z}{\ell}\sqrt{\frac{Q}{2A}}\left(\frac{\partial}{\partial\tau} +\sqrt{A}\frac{\partial}{\partial z} \right),
\quad \frac{\partial}{\partial U}  =\frac{z}{\ell}\sqrt{\frac{Q}{2A}}\left(\frac{\partial}{\partial\tau} -\sqrt{A}\frac{\partial}{\partial z} \right).
\label{eq016}
\end{equation}
With a simple choice $Q=1$, we obtain
\begin{equation}
 \theta_\pm =\frac{v}{\ell\sqrt{2A}} \left(\pm\sqrt{A} - v\right)\frac{\dd \ln\mathcal{V}}{\dd v}
  =\frac{3}{\sqrt2 \ell} \frac{v \mp\sqrt{A}}{B^{1/2}}.
   \label{eq:theta}
\end{equation}

\subsection{Trapping horizons}
\label{trapping}
According to Eq.\ \eqref{eq:theta},  the ingoing null expansion  $\theta_-$ is always positive
 while the outgoing null expansion $\theta_+$ vanishes
 when
$\sqrt{A} = v$, or, equivalently, when
\begin{equation}
  (A-v^2) B=k^2v^8 - kv^6 - 2kv^4 - v^2 + 1 = 0 .
  \label{eq:hcond}
\end{equation}
This condition defines the apparent (trapping) horizons \cite{Hayward}. 
Condition \eqref{eq:hcond} also locates the event horizon. A radial outgoing null ray
obeys $\tau\,\dd v/\dd\tau = \sqrt{A}-v$, so a null generator remains at fixed $v$
precisely when $\sqrt{A}(v) = v$ --- the same equation. \textbf{Event and apparent horizons
therefore coincide.} The reason is structural: the solution is self-similar under
$(\tau,z)\to(\lambda\tau,\lambda z)$, the event horizon of a self-similar spacetime must
itself be scale-invariant, and for a scale-invariant cone the teleological and local
conditions degenerate to the same statement.

Equation \eqref{eq:hcond} is solvable in closed form. Setting $u = \sqrt{k}\,v^2$ it
becomes $\sqrt{k}\left(u^2-1\right)^2 = u\left(u^2+1\right)$; dividing by $u^2$ and
setting $w = u + u^{-1}$ gives $\sqrt{k}\left(w^2-4\right) = w$, whence
\begin{equation}
  w_* = \frac{1+\sqrt{16k+1}}{2\sqrt{k}} .
\end{equation}
The two roots of $u^2 - w_* u + 1 = 0$ satisfy $u_1u_2 = 1$ identically, so
\begin{equation}
  v_1 v_2 = \frac{1}{\sqrt{k}} = v_*^2,
\label{eq010}
\end{equation}
and 
\begin{equation}
  v_{1,2} k^{1/4} = \frac{1}{\sqrt2}\left(w_*\mp \sqrt{w_*^2-4}
\right)^{1/2}
\label{eq020}
\end{equation}
The two horizons are an exact inversion pair about the throat, as \eqref{eq:inv} requires.
%
\begin{center}
\begin{tabular}{lccccc}
\hline
$k$ & $0.25$ & $1$ & $4$ & $25$ & $100$ \\
\hline
$v_1\,k^{1/4}$ & $0.5882$ & $0.6932$ & $0.7750$ & $0.8527$ & $0.8938$ \\
\hline
$v_2\,k^{1/4}$ & $1.7000$ & $1.4426$ & $1.2903$ & $1.1728$ & $1.1188$ \\
\hline
\end{tabular}
\end{center}
The pair closes in on the throat, at $v_* k^{1/4} = 1$, as $k$ grows.
 The transverse metric at the horizons  given by (\ref{eq022}) with $v$ replaced by $v_i$, $i=1,2$,
 is a hyperbolic three-space of curvature radius
$(\ell/v_i) (1+kv_i^{\new{4}})^{1/2} $.
Note that the metric and the curvature radius are $\tau$-independent.

It is worth analyzing what happens to the horizons in the two limiting cases: $k\rightarrow 0$ and $k\rightarrow \infty$.
Consider first the limit $k\rightarrow \infty$. In this limit, we find
\begin{equation}
  kv_{1,2}^4 =1\mp \sqrt2 k^{-1/4} +\mathcal{O}(k^{-1/2}),
\label{eq060}
\end{equation}
so both $v_1k^{1/4}$ and $v_2k^{1/4}$ tend to unity
and, according to (\ref{eq024}), the proper distances from the \new{throat} $\lambda_i=\ell\ln v_i k^{1/4}$ tend to zero.
Hence, in this limit, the horizons meet at the throat. 
Next, consider the limit $k\rightarrow 0$. In this case, we find
\begin{eqnarray}
&&v_1k^{1/4} \rightarrow k^{1/4}, \quad \lambda_1 \rightarrow -\infty  \nonumber\\
&&v_2k^{1/4}\rightarrow 1/ k^{1/4}, \quad \lambda_2 \rightarrow \infty 
\label{eq061}
\end{eqnarray}
Hence, the horizons approach their respective boundaries as $k\rightarrow 0$. 

It is tempting to draw an analogy with the Schwarzschild BH: we can associate the magnitude $|\lambda|$ of the distance of a horizon to the throat with the size or mass of a BH. Since the distance to the throat increases \new{monotonically} with $1/k$, the parameter $1/k$ measures the size of the associated BH.  

\subsection{Isentropic expansion at the holographic boundary}
\label{isentropic}
The constancy of the transverse metric  (\ref{eq022}) has a fluid counterpart on the boundary.
By Bekenstein--Hawking \cite{Bekenstein, Hawking}, the area of the horizon measures
entropy. The cross-sectional area density  that follows from (\ref{eq022}) 
\begin{equation}
  \dd A =
  \frac{\ell^3}{v_i^3}\left(1+kv_i^4\right)^{3/2}\,\sinh^2\! y\,\sin\vartheta\, \dd y\,\dd\vartheta\,\dd\varphi,
\end{equation}
is constant per unit comoving coordinate volume.

On the fluid side, a conformal fluid in $3+1$ dimensions has entropy density
$s = (\rho+p)/T$, where $p=\rho/3=(\pi^2/90)T^4$ per each massless \new{species} \cite{landau}, so
$s= 4p/T \propto T^3$. With (\ref{eq021})
 this gives $s\propto\tau^{-3}$,
while the comoving volume element of the Milne boundary metric
\begin{equation}
  \dd s^2\big|_{\rm bound} = d\tau^2-
 \tau^2\left(\dd y^2 + \sinh^2\! y\,\dd\Omega^2\right)
  \label{eq023}
\end{equation}
 is
\begin{equation}
  \dd V = \sqrt{-g}\, \dd y\,\dd\vartheta\,\dd\varphi= \tau^3\sinh^2\!y \,\sin\vartheta\,\dd y \,\dd\vartheta\,\dd\varphi.
   \label{eq0023}
\end{equation}
The entropy contained in a comoving region 
\begin{equation}
  \dd S = s\tau^3\sinh^2\!y \,\dd y \,\dd \Omega \;=\; \text{const}\, \sinh^2\!y \,\sin\vartheta\,\dd y \,\dd\vartheta\,\dd\varphi
\end{equation}
is conserved as it must be for an isentropic expansion.
Hence, bulk geometry and boundary thermodynamics agree.

\begin{figure}[t]
  \centering
  \includegraphics[width=0.8\textwidth]{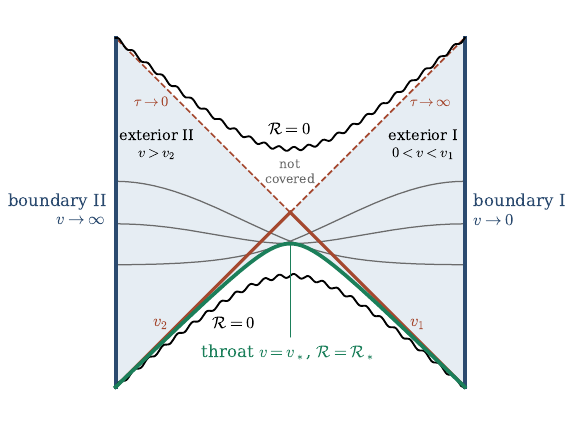}
  \caption{Conformal diagram of the radial sector for $k=1$. The Fefferman--Graham coordinates cover the
  shaded region: exterior I ($0<v<v_1$), exterior II ($v>v_2$) and the part of the interior with $v_1<v<v_2$ and
  $\mathcal{R}_*<\mathcal{R}<\mathcal{R}_{\rm h}$. The solid red lines are the horizons $v_1$ and $v_2$; the dashed
  red lines are the horizons reached for $\tau\to\infty$ and $\tau\to 0$. The green line is the throat $v=v_*$,
  and the wavy lines are the singularity $\mathcal{R}=0$. The grey lines are surfaces of constant $\tau$, which
  connect the two boundaries and touch the throat.}
  \label{fig:penrose}
\end{figure}

\section{Global structure}
\label{sec:global}

The self-similarity makes the radial problem static, which fixes the causal structure
completely. Setting $z = v\tau$ and $\tilde{\tau} = \ln\tau$, the line element \eqref{eq:bulk} loses
time-dependence,
\begin{equation}
  \dd s^2= \frac{\ell^2}{v^2}
  \left[\left(A-v^2\right)\dd\tilde{\tau}^2 - 2v\,\dd\tilde{\tau}\,\dd v - \dd v^2-B\left(\dd y^2 + \sinh^2\! y\, \dd\Omega^2\right)\right] ,
\label{eq007}
\end{equation}
where $B$ is defined by \eqref{eq027}.
Then, the vector
\begin{equation}
 \xi^\alpha=g^\alpha_0
\label{eq004}
\end{equation}
 is a timelike Killing vector and the surface $A=v^2$ is a Killing horizon. Completing the square with
$\dd \tilde{t} = \dd\tilde{\tau} - v\,\dd v/(A-v^2)$ diagonalises the radial part of (\ref{eq007}) into standard static form,
\begin{equation}
  \dd s^2_{\rm rad} = \frac{\ell^2}{v^2}
  \left[f\,\dd \tilde{t}^2 - \frac{A}{f}\,\dd v^2\right] ,
  \qquad f(v) = A(v) - v^2 ,
  \label{eq:static}
\end{equation}
whose lapse $f$ has for numerator the horizon polynomial \eqref{eq:hcond}.
Thus
$f>0$ for $v<v_1$, $f<0$ for $v_1<v<v_2$, and $f>0$ for
$v>v_2$. As shown below, this pattern appears because the coordinate $v$ covers the region $\mathcal{R}\geq\mathcal{R}_*$ twice. The two
outer regions are static exteriors; between the horizons $\partial_\alpha v$ is \emph{timelike}.
Since $v_1v_2 = k^{-1/2} = v_*^2$, the throat is the geometric mean of the two horizons
and therefore lies strictly inside the region where $f<0$. The surface $v=v_*$ is
spacelike and corresponds to $\mathcal{R}_*$, the smallest radius covered by the coordinate $v$. Figure~\ref{fig:penrose} shows the resulting diagram.

\paragraph{Remark 2} Radial null rays obey the autonomous flow
$\dd v/\dd\tilde{\tau} = \pm\sqrt{A}-v$, upper sign for outgoing, lower for ingoing. The ingoing branch has $\dd v/\dd\tilde{\tau}<0$ everywhere, whereas the outgoing branch has $\dd v/\dd\tilde{\tau}<0$ between $v_1$ and $v_2$. Hence,
outgoing rays launched from the boundary I asymptote to
$v_1$ without reaching the throat. Similarly, every outgoing ray launched from the boundary II asymptotes to
$v_2$. The two boundaries are causally
disconnected: the geometry is an Einstein--Rosen bridge, not a traversable wormhole.

\subsection*{Relation to the hyperbolic AdS--Schwarzschild black hole}

It is instructive to express the static form \eqref{eq:static} in terms of the transverse radius $\mathcal{R}$ defined in \eqref{eq:profile}. In terms of the variable $v$ we have
\begin{equation}
 \mathcal{R}=\frac{\ell}{v}\sqrt{B}.
\label{eq070}
\end{equation}
Using \eqref{eq070} to eliminate $v$ in \eqref{eq007}, we find
\begin{equation}
 \dd s^2= \ell^2F\,\dd\tilde{t}^2-\frac{\dd\mathcal{R}^2}{F}-\mathcal{R}^2\left(\dd y^2 + \sinh^2\! y\, \dd\Omega^2\right),
\label{eq071}
\end{equation}
where
\begin{equation}
 F=\frac{\mathcal{R}^2}{\ell^2}-1-\frac{4k\ell^2}{\mathcal{R}^2}.
\label{eq072}
\end{equation}
Hence, our bulk geometry is equivalent to the $\ads_5$--Schwarzschild black hole with a hyperbolic horizon \cite{Birmingham,CHM} and the mass parameter $4k\ell^2$. The function $F$ vanishes at
\begin{equation}
 \mathcal{R}_{\rm h}^2=\frac{\ell^2}{2}\left(1+\sqrt{16k+1}\right).
\label{eq073}
\end{equation}
Due to \eqref{eq010}, both horizons $v_1$ and $v_2$ correspond to the same radius $\mathcal{R}_{\rm h}$. Note that the throat is located at $\mathcal{R}_*=\sqrt2\,\ell\,k^{1/4}<\mathcal{R}_{\rm h}$ and the coordinate $v$ covers only the range $\infty>\mathcal{R}\geq\mathcal{R}_*$.

Next, consider the Kretschmann scalar \eqref{eq:kretschmann}. Expressed in terms of $\mathcal{R}$, it takes the form
\begin{equation}
 \mathfrak{R}^2 = 8\left[5 + \frac{144\,k^2\ell^8}{\mathcal{R}^8}\right].
\label{eq074}
\end{equation}
Clearly, $\mathfrak{R}^2$ diverges in the limit $\mathcal{R}\rightarrow 0$. However, the region $\mathcal{R}<\mathcal{R}_*$ is not covered by the Fefferman--Graham coordinates.

\subsection*{Surface gravity}
We define the surface gravity in terms of the Killing field  (\ref{eq004}) that is null on the horizon. The surface gravity   $\kappa$ may be calculated using a conformally invariant expression \cite{wald,jacobson}
\begin{equation}
 g^{\alpha\beta}\partial_\beta |\xi|^2 =- 2\kappa \xi^\alpha
\label{eq005}
\end{equation}
where
\begin{equation}
  |\xi|^2 =g_{\alpha\beta} \xi^\alpha\xi^\beta
\label{eq006}
\end{equation}
Using (\ref{eq005}) and (\ref{eq007}) without the conformal factor $\ell^2/v^2$, we find
\begin{equation}
  \kappa =\frac{v}{2A}\frac{\partial}{\partial v}\left(A-v^2\right)
\label{eq008}
\end{equation}
evaluated on a horizon. A straightforward calculation yields a simple expression
\begin{equation}
  \kappa_i =\frac{1/x_i+6+x_i}{x_i-1/x_i}
\label{eq009}
\end{equation}
where $x_i=kv_i^4$, $i=1,2$. Due to (\ref{eq010}) we have $\kappa_2=-\kappa_1$, $\kappa_1<0$, and $\kappa_2>0$.
Evidently, the corresponding horizon temperature 
\begin{equation}
  T=\frac{1}{2\pi}|\kappa_i|
\end{equation}
 is the same for both horizons.

It is instructive to analyze the thermal behavior for large and small horizon distances to the throat.  To this end,  consider the limits $k\rightarrow 0$ and $k\rightarrow \infty$ of the expression (\ref{eq009}).
With help of  \eqref{eq060}  and \eqref{eq061} we find
 \begin{eqnarray}
&&T \rightarrow 1/(2\pi), \qquad\qquad\mbox{as}\quad k\rightarrow 0\; (\lambda \rightarrow \mp\infty),  \nonumber\\
&&T \rightarrow  ( \sqrt2/\pi) k^{1/4}, \qquad \mbox{as}\quad k\rightarrow \infty\; (\lambda \rightarrow 0) .
\label{eq025}
\end{eqnarray}
Hence, as in the Schwarzschild BH, the horizon temperature decreases as the BH size increases and goes to infinity as the size of the BH goes to zero. However, unlike the Schwarzschild BH, in the limit of an infinitely large BH, the temperature approaches a constant rather than zero.

\section{Entanglement entropy of a boundary subregion}
\label{sec:ee}
The entropy-area relation arises in the context of AdS/CFT duality. 
According to AdS/CFT, the entanglement entropy, being basically tied to the gravity in the bulk, should reflect fundamental features of the boundary gauge theory.
Unlike the usual entanglement entropy, holographic entanglement entropy depends on the geometry in the bulk.

The holographic entanglement entropy $S$ in a 3+1-dimensional boundary field theory is defined 
for a 3-dimensional subsystem $\Sigma$ that has an
arbitrary two-dimensional boundary $\partial\Sigma$. 
To calculate the entanglement entropy in our system, we use the area law prescription \cite{RT,RT2} (see \cite{HRT} for the covariant generalization) 
\begin{equation}
	S=\gamma \frac{\mbox{Area}(\Sigma)}{\ell^3} +\mbox{subleading terms}
	\label{eq600}
\end{equation}
Here, $\Sigma$ is the static minimal-area hypersurface in
the 4+1-dimensional bulk with boundary $\partial\Sigma$ and $\gamma$ is a constant that depends on the system.
Note that this area law--actually in our case the volume law since the hypersurface $\Sigma$ is three-dimensional--looks very similar to the BH Bekenstein-Hawking entropy \cite{Bekenstein,Hawking}
which is proportional to the area of the event horizon
\begin{equation}
	S= \frac{\mbox{Horizon area}}{4 G_{\rm N}}
	\label{eq601}
\end{equation}
where $G_{\rm N}$ is the Newton constant.

To construct the hypersurface $\Sigma$, it is convenient to change the coordinates from proper time $\tau$ and rapidity $y$ to
\begin{equation}
t=\tau \cosh y,  \qquad  r=\tau \sinh y.
\label{eq029}
\end{equation}
Using 
\begin{equation}
  A - B = \frac{\left(1-kv^4\right)^2}{1+kv^4} - \left(1+kv^4\right)
        = -\,\frac{4kv^4}{B},
\end{equation}
the metric \eqref{eq:bulk} takes the form
\begin{equation}
  \dd s^2 = \frac{\ell^2}{z^2}\left[
    B\left(\dd t^2 - \dd r^2 - r^2\dd\Omega^2\right)
    - \frac{4kv^4}{B}\,\dd\tau^2 - \dd z^2 \right],
  \qquad v^4 = \frac{z^4}{\left(t^2-r^2\right)^2}.
  \label{eq:poincare}
\end{equation}
Next, consider a smooth hypersurface $\Sigma$ defined by $t=\mbox{const}$ and $z=z(r)$, extending from $z=0$ to a maximal $z_c$, with a spherical base of radius $R$ at $z=0$. 
The induced metric on $\Sigma$ is given by 
\begin{equation}
  \dd s_\Sigma^2 = \frac{\ell^2}{z^2}\left[
    (B+4\frac{kv^4}{B}\frac{r^2}{\tau^2}+z'^2 )\dd r^2 + r^2 B\dd\Omega^2
    \right],
  \label{eq050}
\end{equation}
where the prime $^\prime$ denotes a derivative with respect to $r$ and we have used $\dd \tau=-(r/\tau) \dd r$ that follows from
 \eqref{eq029} and $\dd t=0$.
Following \cite{RT}, the entanglement entropy is obtained by minimizing the area functional  
\begin{equation}
 \mathcal{A}[z]=\int \sqrt{g_\Sigma} \, \dd r \dd \theta \dd\phi = 4\pi \ell^3 \int_0^R \dd r  \mathcal{L}
\label{eq051}
\end{equation}
where 
\begin{equation}
\mathcal{L} =\frac{r^2B}{z^3} \sqrt{B+4\frac{kv^4}{B}\frac{r^2}{\tau^2}+z'^2}.
\label{eq052}
\end{equation}
The extremum of \eqref{eq051} is obtained by solving the Euler-Lagrange equation  
\begin{equation}
\frac{\partial}{\partial r}\frac{\partial \mathcal{L}}{\partial z'}-\frac{\partial \mathcal{L}}{\partial z}=0 ,
\label{eq032}
\end{equation}
and plugging the solution $z(r)$ into \eqref{eq051}.  Next, we solve \eqref{eq032} analytically for $k=0$ and for the first order expansion
of \eqref{eq051} in $k$.

\subsection{The extremal surface in the  $k=0$ bulk geometry}
The metric   \eqref{eq:poincare} with $k=0$ 
takes the form
\begin{equation}
  \dd s^2 = \frac{\ell^2}{z^2}\left[
    \dd t^2 - \dd r^2 - r^2\dd\Omega^2
    - \dd z^2 \right],
 \label{eq054}
\end{equation}
This is pure $\ads_5$ in Poincar\'e coordinates. The transformation (\ref{eq029}) casts the Milne boundary metric
 \eqref{eq023} into the Minkowski metric in spherical coordinates.

Next, we consider a hypersurface $\Sigma_0$ for the induced metric \eqref{eq054} defined in the same way as previously for any $k\geq 0$. The induced metric on $\Sigma_0$ is given by 
\begin{equation}
  \dd s_{\Sigma_0}^2 = \frac{\ell^2}{z^2}\left[
    (1+z'^2 )\dd r^2 + r^2\dd\Omega^2
    \right],
  \label{eq030}
\end{equation}
The area functional $\mathcal{A}_{k=0}[z]$ of $\Sigma_0$ is   given by \eqref{eq051}
with 
\begin{equation}
\mathcal{L} =\frac{r^2}{z^3} \sqrt{1+z'^2 }.
\label{eq033}
\end{equation}
It may be easily verified that the solution to the field equation (\ref{eq032}) is a hemisphere
\begin{equation}
z^2+r^2=R^2
\label{eq034}
\end{equation}
with the base placed at the boundary $z=0$ of AdS$_5$.
The radius $R$ is the integration constant fixed by the requirement $r=R$ at the $z=0$ boundary.
At $r=0$  where $z'=0$, the function $z(r)$ has a maximum, with value  $z=R$. 

Plugging the solution \eqref{eq034} into \eqref{eq051} with
\eqref{eq033}, the area can be expressed as an integral over $z$
\begin{equation}
\mathcal{A}(0)= 4\pi \ell^3 R \int_0^R  \frac{\dd z}{z^3} \sqrt{R^2-z^2 },
\label{eq035}
\end{equation}
where the argument of  $\mathcal{A}$ refers to $k=0$.
Since the integral diverges at the lower bound, we regularize it by introducing a cutoff, e.g., in the form $\varepsilon R$, where $\varepsilon$ is small. Then, the result can be expressed in terms of elementary functions.
Note that the regularized area $\mathcal{A}(0)$ does not depend on the upper bound $R$ and depends only on the cutoff $\varepsilon$.

 For later convenience, it is useful to express the solution \eqref{eq034} and the area in terms of $v$ and $y$. Using (\ref{eq029}), equation \eqref{eq034} can be expressed in  terms of a function  $v=v(y)$. 
First, from the condition $t=\mbox{const}$ and using \eqref{eq029}
we parameterize
\begin{equation}
\tau \cosh y= \tau_0\cosh y_0,  \qquad  R=\tau_0 \sinh y_0.
\label{eq036}
\end{equation}
Then, from  the definition $v=z/\tau$ and \eqref{eq034}, we find
\begin{equation}
v^2+\sinh^2 y =\tanh^2 y_0 \cosh^2 y
\label{eq040}
\end{equation}
The point $y_0$ where $v=0$ corresponds to $r=R$, so the perimeter of the base of $\Sigma_0$ at the AdS$_5$ boundary
maps to a sphere of radius $y_0$.
The turning point is at $y=0$ where $\dd v/ \dd y=0$ and $v$ reaches the maximum $v_c$ equal to
\begin{equation}
v_c=\tanh y_0.
\label{eq041}
\end{equation}
Clearly, the turning point will never penetrate behind the limit $v=1$, which, according to \eqref{eq061}, is the
location of the horizon in the limit $k\rightarrow 0$.

Next, the regularized integral \eqref{eq035} can be shown to transform into 
\begin{equation}
  \mathcal{A}(0) = 4\pi\ell^3\!\int_0^{y_\varepsilon}\!\!\dd y\,\sinh^2\!y\,\frac{1}{v^3}
  \sqrt{\,1 + \frac{(\dd v/ \dd y)^2}{1-v^2}} , 
  \label{eq042}
\end{equation}
where $v$ is given by  \eqref{eq040} and the upper bound satisfies
\begin{equation}
\tanh y_\varepsilon=\sqrt{1-\varepsilon^2} \tanh y_0,
\label{eq043}
\end{equation}
or, at the lowest order,
\begin{equation}
y_\varepsilon=y_0-\frac{\varepsilon^2}{2} \sinh y_0  \cosh y_0.
\end{equation}

\subsection{Expansion in $k$ at first order}
\label{firstorder}
Consider next the first order in the expansion of $\mathcal{A}$ in $k$.
Restricting \eqref{eq:poincare} to \eqref{eq034} -- where
$\dd t = 0$, $z' = -r/z$, and $\dd\tau/\dd r = -r/\tau$ --- the induced spatial metric on $\Sigma$ is
\begin{equation}
ds_\Sigma^2 = \frac{\ell^2}{z^2}\left[ \left(B + \frac{4kv^4}{B}\frac{r^2}{\tau^2} + \frac{r^2}{z^2}\right)dr^2
 + B\,r^2 \dd\Omega^2\right] ,
\end{equation}
with $z^2 = R^2-r^2$ and $\tau^2 = R^2\coth^2 y_0-r^2$ along the surface. At $k=0$ this gives the
familiar $\sqrt{g_{\Sigma_0}} = \ell^3R\,r^2\sin\theta/z^4$, whose integral carries the
usual UV divergence. Expanding to first order, and subtracting $\mathcal{A}(0)$ we obtain
\begin{equation}
  \Delta\mathcal{A} = \mathcal{A}(k)-\mathcal{A}(0)
  = 4\pi k\ell^3\!\int_0^R\!\dd r\,\frac{r^2}{\tau^4}
  \left[\frac{\left(R^2-r^2\right)}{2R}\!\left(1+\frac{4r^2}{\tau^2}\right)\!+R\right].
  \label{eq:dA}
\end{equation}
The factor $v^4 = z^4/\tau^4$ cancels the $z^{-4}$ of the measure, so \eqref{eq:dA} is
UV-finite and requires no regulator --- as expected.

Substituting $r = Rx$ reduces \eqref{eq:dA} to a rational integral, which evaluates
to
\begin{equation}
   \Delta \mathcal A = 4\pi \ell^3 k
  \left(\sinh^2\! y_0 + 3 - 3\,y_0\coth y_0\right).
  \label{eq:dS}
\end{equation}
According to \eqref{eq600}, 
the associated entanglement  entropy is
\begin{equation}
  S_k=\gamma \frac{\Delta \mathcal A}{\ell^3} + \mbox{subleading terms}
  \label{eq056}
\end{equation}
 Numerical integration of \eqref{eq:dA} agrees with \eqref{eq:dS} to six significant figures over
$0.5 \le R/\tau_0 \le 10$.

To fix the constant $\gamma$, we compare the result with the comoving area--comoving volume--of the base of the hypersurface $\Sigma$
at the boundary defined as 
\begin{equation}
 V_{\rm com}  =4\pi \ell^3\int_0^{y_0}\sinh^2 y \,\dd y = 2\pi \ell^3 
  \left(\sinh y_0  \cosh y_0-y_0\right)
  \label{eq055}
\end{equation}
Assuming that the subleading terms vanish in the limit of large  $y_0$ we find
\begin{equation}
  \lim_{y_0\rightarrow \infty}   \frac{\Delta \mathcal A}{ V_{\rm com}} = 2k
  \label{eq059}
\end{equation}
 Next, assuming that in this limit our $S_k$ approaches the Bekenstein-Hawking horizon entropy
\begin{equation}
 S_{\rm com}  =\frac{V_{\rm com}}{4\ell^3},
  \label{eq057}
\end{equation}
we find 
\begin{equation}
 \gamma=\frac{1}{8k}.
  \label{eq058}
\end{equation}

\paragraph{Remark 3}
 Expressions \eqref{eq:dS} and \eqref{eq055} depend on $y_0$
alone. A region of fixed rapidity is comoving; the scaling isometry maps it to itself at
later proper time. This property holds for any transverse area including the throat. 
As shown in section \ref{isentropic}, the entropy of the associated conformal fluid at the boundary is conserved.

\begin{figure}[t]
  \centering
  \includegraphics[width=0.75\textwidth]{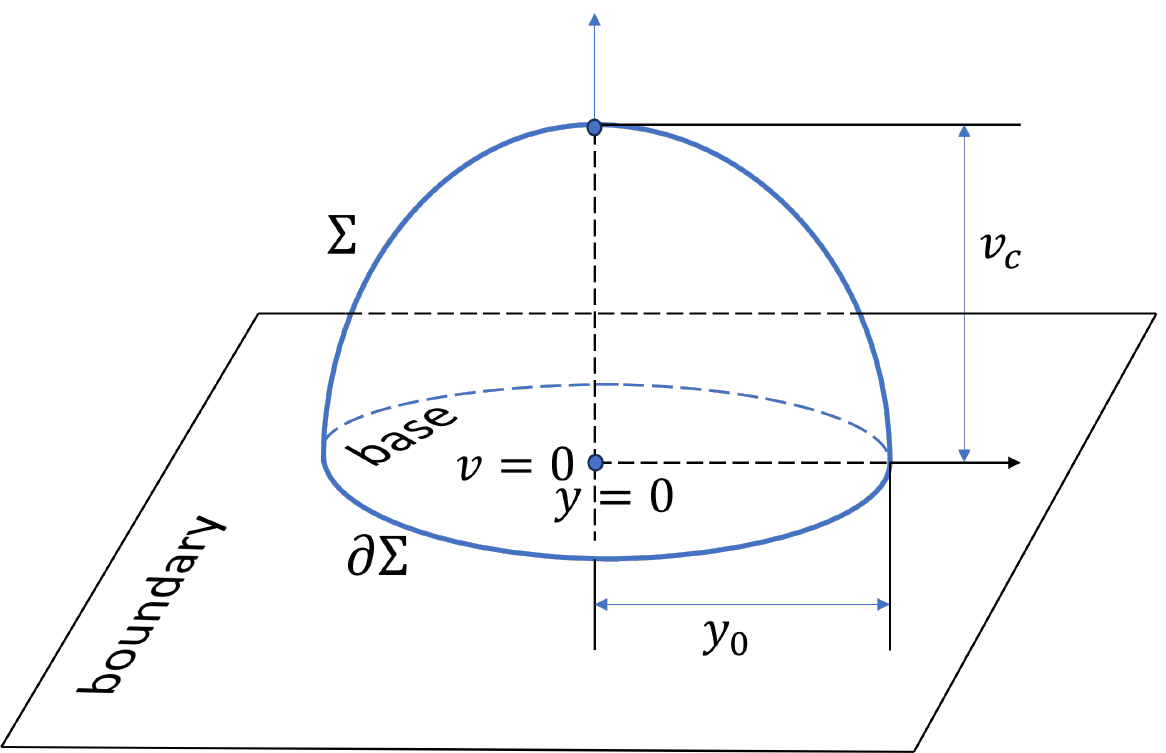}
  \caption{Turret geometry employed to calculate the entanglement entropy.}
  \label{fig2}
\end{figure}

\subsection{The extremal surface for $k>0$ beyond first order}
\label{sec:nl}
To calculate the entanglement entropy for arbitrary $k$, it is convenient to start from the static representation of the bulk geometry \eqref{eq007}. Consider 
a smooth hypersurface $\Sigma$ in the form of turret defined by $\tilde{t}=\mbox{const}$ and $v=v(y)$,  extending from $v=0$ to a maximal $v_c$ with  a spherical base of radius $y_0$ at $v=0$ as illustrated in Fig.\ \ref{fig2}. The induced metric on $\Sigma$ is given by 
\begin{equation}
  \dd s_\Sigma^2 = \frac{\ell^2}{v^2}\left[
    \left(B+\frac{A\,v'^ 2}{A-v^2}\right)\dd y^2 + B \sinh^2\! y\, \dd\Omega^2
    \right],
  \label{eq037}
\end{equation}
where the prime $^\prime$ denotes a derivative with respect to $y$.
As before, the entanglement entropy is obtained by minimizing the area functional  
\begin{equation}
  \mathcal{A}[v] = 4\pi\ell^3\!\int_0^{y_0}\!\!\dd y\,\sinh^2\!y\,\frac{B}{v^3}
  \sqrt{\,B + \frac{A\,v'^2}{A-v^2}\,}  .
  \label{eq:redA}
\end{equation}
The corresponding  Euler--Lagrange equation 
\begin{equation}
\frac{\partial}{\partial y}\frac{\partial \mathcal{L}}{\partial v'}-\frac{\partial \mathcal{L}}{\partial v}=0 ,
\label{eq038}
\end{equation}
with
\begin{equation}
\mathcal{L} =\sinh^2\!y\,\frac{B}{v^3}
  \sqrt{\,B + \frac{A\,v'^2}{A-v^2}\,} ,
\label{eq039}
\end{equation}
is integrated numerically. Surfaces are obtained by
shooting on the turning-point depth $v_c = v(0)$, with the divergence removed by
subtracting the $k=0$ minimal area $\mathcal{A}(0)$. The computed quantity is
$\Delta\mathcal{A} = \mathcal{A}(k)-\mathcal{A}(0)$ at equal $y_0$, in which the cutoff
cancels identically.

\begin{figure}[t]
  \centering
  \includegraphics[width=0.9\textwidth]{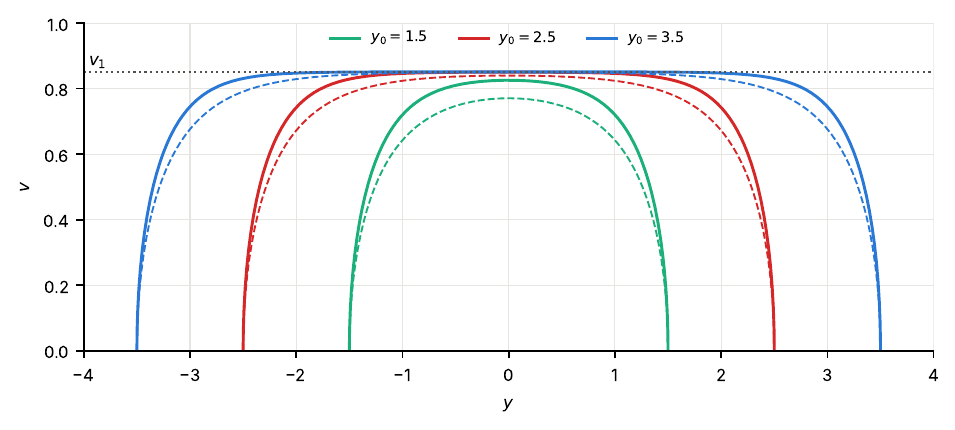}
  \caption{The cross section of $\Sigma$ for $k=0.2$ and $y_0=1.5$ (green), 2.5 (red), and 3.5 (blue line): the numerical solution of \eqref{eq038} (solid) and the approximation \eqref{eq066} (dashed).}
  \label{fig5}
\end{figure}

\begin{figure}[t]
\centering
  \includegraphics[width=\textwidth]{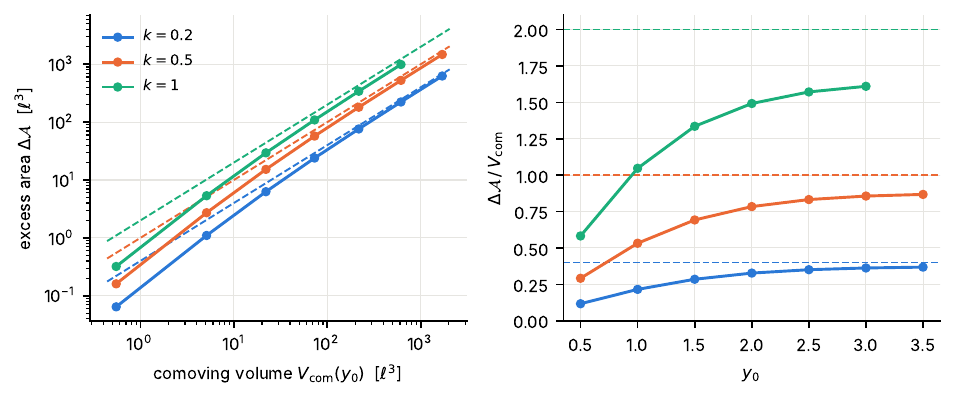}
  \caption{Excess area $\Delta\mathcal{A}$ of the extremal surface against the comoving
  volume $V_{\rm com}$ \eqref{eq055} of the region (left), and their ratio as a function of $y_0$
  (right), for $k = 0.2$, $0.5$ and $1$. The dashed lines mark the first-order value
  $\Delta\mathcal{A}/V_{\rm com} = 2k$. At $k = 1$, $y_0 = 3.5$, the solver does not converge, and the
  point is omitted.}
  \label{fig3}
\end{figure}

At $k=0$ the solver returns $v_c = \tanh y_0$ to eight significant
figures, reproducing the hemisphere \eqref{eq034}. At small $k$ it reproduces
\eqref{eq:dS}: $\Delta\mathcal{A}/\bigl(k\ell^3\bigr)$ divided by
$4\pi[\sinh^2\!y_0+3-3y_0\coth y_0]$ gives $0.9998$, $0.9991$ and $0.9973$ at
$y_0 = 0.5, 1.0, 1.5$ for $k=0.02$. The values in Table \ref{table1} and Fig.\ \ref{fig3} are computed with the cutoff at $v=10^{-3}$. They change
by less than $10^{-4}$ in relative terms when the cutoff is increased to $3\times10^{-3}$; for smaller cutoffs the
subtraction loses accuracy at large $y_0$.

Based on the exact result for $k=0$, the solution $v=v(y)$ to \eqref{eq038}  for $k> 0$ can be roughly approximated by 
an analytical expression
\begin{equation}
v=v_1 \sqrt{\tanh^2 y_0\cosh^2 y-\sinh^2 y}
\label{eq066}
\end{equation}
where $v_1$ is the location of the horizon given by  \eqref{eq020}. The function \eqref{eq066}   is depicted in Fig.\ \ref{fig5}, together with the numerical solution to \eqref{eq038},
for $k=0.2$ and several values of $y_0$. The plots represent
the cross section of the hypersurface $\Sigma$ by a vertical plane through $y=0$. As $ y_0$ increases, the top flattens and approaches the horizon. As in the $k=0$ case, the turning point at $y=0$ where $v=v_c=v_1 \tanh y_0$ cannot penetrate behind the horizon at $v=v_1$.

\subsection{The area law}
The entanglement entropy associated with the area $\Delta\mathcal{A}$ is given by  \eqref{eq056}, where $\gamma$ is a constant that depends on $k$.
In the large $y_0$ limit, we expect that $\Delta\mathcal{A}$ approaches $V_{\rm com}$ multiplied by a $ k$-dependent constant that may be approximated by
$2k$ for small $k$. This behavior is expected based on the results of Sec. \ref{firstorder} and on the results presented in Table \ref{table1} and Fig.\ \ref{fig3}. The measured ratios $\Delta\mathcal{A}/V_{\rm com}$ lie somewhat below the
first-order value $2k$ --- ratios $0.92$, $0.87$, $0.81$ at $k=0.2, 0.5, 1.0$ --- so over
the range probed the answer remains close to linear in $k$. 
\begin{table}[h!]
\small\caption{The endpoint $v_c$ and the area $\Delta\mathcal{A}$ as functions of $k$ and $y_0$. The horizon location $v_1$ is the lower solution to \eqref{eq:hcond} and
$V_{\rm com}$ is the comoving volume \eqref{eq055}.}
\begin{center}
\begin{tabular}{cccccc}
\hline
$k$ & $y_0$ & $v_c$ & $v_c/v_1$ & $\Delta\mathcal{A}/\ell^3$ &
$\Delta\mathcal{A}/V_{\rm com}$ \\
\hline
$0.2$ & $1.0$ & $0.733858$ & $0.86201$ & $1.101$   & $0.21546$ \\
      & $1.5$ & $0.825542$ & $0.96970$ & $6.283$   & $0.28498$ \\
      & $2.0$ & $0.846304$ & $0.99409$ & \new{$23.950$}  & \new{$0.32733$} \\
      & $2.5$ & $0.850384$ & $0.99888$ & \new{$76.227$}  & \new{$0.35062$} \\
      & $3.0$ & $0.851157$ & $0.99979$ & \new{$222.893$} & $0.36252$ \\
      & $3.5$ & $0.851303$ & $0.99996$ & \new{$626.254$} & \new{$0.36826$} \\
\hline
$0.5$ & $1.0$ & $0.701054$ & $0.91597$ & $2.721$    & $0.53241$ \\
      & $2.0$ & $0.764347$ & $0.99867$ & $57.370$   & $0.78410$ \\
      & $3.0$ & $0.765353$ & $0.99998$ & \new{$526.551$}  & \new{$0.85639$} \\
      & $3.5$ & $0.765365$ & $1.00000$ & \new{$1475.703$} & \new{$0.86776$} \\
\hline
\new{$1.0$} & \new{$1.0$} & \new{$0.660480$} & \new{$0.95279$} & \new{$5.352$}   & \new{$1.04711$} \\
      & \new{$2.0$} & \new{$0.693017$} & \new{$0.99973$} & \new{$109.172$} & \new{$1.49209$} \\
      & \new{$3.0$} & \new{$0.693205$} & \new{$1.00000$} & \new{$990.061$} & \new{$1.61025$} \\
\hline
\end{tabular}
\end{center}
\label{table1}
\end{table}
\noindent

Two things happen in the limit of large $y_0$. First, the turning point approaches the horizon: the ratio $v_c/v_1$ reaches
$0.99979$ at $y_0=3$ for $k=0.2$, and unity to five figures by $y_0=3.5$ for $k=0.5$. However, $v_c$ can only reach $v_1$ asymptotically, since, according to V. Hubeny \cite{Hubeny},  the extremal surface cannot penetrate the horizon.  
Second, the ratio
$\Delta\mathcal{A}/V_{\rm com}$ settles to a constant. The excess entropy over the vacuum
is thus extensive in comoving volume, with the surface tracking the horizon over most of
its extent. This is the usual way an area law arises in holography \cite{Hubeny}, here in a
time-dependent background.

\section{Discussion}
\label{discussion}
We have studied the asymptotically $\ads_5$ geometry dual to a conformal fluid in
spherically symmetric, boost-invariant expansion.
In particular, we have identified two apparent horizons. The horizon areas are  time-independent
since the symmetry fixes the constancy of any transverse area.
Constancy of horizon area for an ideal expanding fluid is not new. Figueras et al.\  \cite {FHRR}
 established it for the conformal soliton flow --- also a
spherically expanding plasma with an exact dual --- where they found that the apparent
horizon area stays finite and constant while the event horizon area diverges, and argued
on that basis that the entropy of the dual state tracks the apparent horizon rather than
the event horizon. An equivalent statement holds on the boundary side: ideal Bjorken flow
conserves entropy \cite{Bj}. 

The present solution adds that the two apparent horizons coincide with the event horizons. Because the
geometry is self-similar, both are scale-invariant subspaces and Eq.\ \eqref{eq:hcond} locates
them simultaneously.  
What does not follow from the symmetry is the structure of Sec.\ \ref{sec:hor}: that
$z_*$ is not a horizon, that the horizons form an
inversion pair about it with locations given in closed form by \eqref{eq020}.

Section~\ref{sec:ee} computes the 
holographic entanglement entropy of a boundary subregion bounded by the rapidity $y_0$, suggested as an application
already by Pedraza  \cite{Pedraza} for the longitudinal case. To first order
in $k$ it can be expressed by Eq.\  \eqref{eq:dS} in terms of elementary functions of  $y_0$, validated
against the area law in the large $y_0$ limit. For arbitrary $k$, numerical computations suggest that the ratio of entanglement entropy to the comoving volume tends to a $ k$-dependent constant in this limit.

This result is informative about the symmetry. A region of fixed $y_0$ is comoving, since the scaling isometry maps it to itself. 
For the same reason, as shown in Section \ref{isentropic}, the entropy contained in a comoving region 
is conserved. This entropy conservation corresponds to the boundary fluid expansion isentropy.

An open question is the analytic form of the $k$-dependent constant that $\Delta\mathcal{A}/V_{\rm com}$ approaches at
large $y_0$ (Sec.\ \ref{sec:nl}). Numerically it is close to the linear function $2k$ (Fig.\ \ref{fig3}); deriving it
analytically is left for future work.


\begin{thebibliography}{9}
\bibitem{KLT} K.~Kajantie, J.~Louko and T.~Tahkokallio,
Phys.\ Rev.\ D \textbf{78} (2008) 126011 [arXiv:0809.4875].
\bibitem{BDT} N.~Bili\'c, S.~Domazet and D.~Toli\'c,
\emph{Analog geometry in an expanding fluid from AdS/CFT perspective},
Phys.\ Lett.\ B \textbf{743} (2015) 340 [arXiv:1410.0263].
\bibitem{ER} A.~Einstein and N.~Rosen,
\emph{The particle problem in the general theory of relativity},
Phys.\ Rev.\ \textbf{48} (1935) 73.
%
\bibitem{FHRR} P.~Figueras, V.~E.~Hubeny, M.~Rangamani and S.~F.~Ross,
\emph{Dynamical black holes and expanding plasmas},
JHEP \textbf{0904} (2009) 137 [arXiv:0902.4696].
\bibitem{RT} S.~Ryu and T.~Takayanagi,
Phys.\ Rev.\ Lett.\ \textbf{96} (2006) 181602 [hep-th/0603001].
\bibitem{RT2}
S.~Ryu and T.~Takayanagi,
JHEP \textbf{08}, 045 (2006)
  [arXiv:hep-th/0605073 [hep-th]].
\bibitem{dHSS} S.~de~Haro, S.~N.~Solodukhin and K.~Skenderis,
\emph{Holographic reconstruction of spacetime and renormalization in the AdS/CFT correspondence},
Commun.\ Math.\ Phys.\ \textbf{217} (2001) 595 [hep-th/0002230].
\bibitem{BT2012} N.~Bili\'c and D.~Toli\'c,
\emph{Analogue surface gravity near the QCD chiral phase transition},
Phys.\ Lett.\ B \textbf{718} (2012) 223 [arXiv:1207.2869].
\bibitem{BT2013a} N.~Bili\'c and D.~Toli\'c,
\emph{Trapped surfaces in a hadronic fluid},
Phys.\ Rev.\ D \textbf{87} (2013) 044033 [arXiv:1210.3824].
\bibitem{BT2013b} N.~Bili\'c and D.~Toli\'c,
\emph{FRW universe in the laboratory},
Phys.\ Rev.\ D \textbf{88} (2013) 105002 [arXiv:1309.2833].
%
\bibitem{AST} P.~S.~Apostolopoulos, G.~Siopsis and N.~Tetradis,
Phys.\ Rev.\ Lett.\ \textbf{102} (2009) 151301 [arXiv:0809.3505].
 \bibitem{tetradis} 
  N.~Tetradis,
  JHEP {\bf 1003},  (2010) 040
  [arXiv:0905.2763 [hep-th]]. 
%
\bibitem{JP} R.~A.~Janik and R.~B.~Peschanski,
Phys.\ Rev.\ D \textbf{73} (2006) 045013 [hep-th/0512162].
\bibitem{JP2} R.~A.~Janik and R.~B.~Peschanski,
\emph{Gauge/gravity duality and thermalization of a boost-invariant perfect fluid},
Phys.\ Rev.\ D \textbf{74} (2006) 046007 [hep-th/0606149].
%
\bibitem{lobo}
F.~S.~N.~Lobo,
Int. J. Mod. Phys. D \textbf{25}, no.07, 1630017 (2016)
[arXiv:1604.02082 [gr-qc]].
\bibitem{guendelman}
E.~Guendelman, E.~Nissimov, S.~Pacheva and M.~Stoilov,
\emph{Kruskal-Penrose Formalism for Lightlike Thin-Shell Wormholes},
Springer Proc. Math. Stat. \textbf{191}, 245-259 (2016)
doi:10.1007/978-981-10-2636-2{\_}15
[arXiv:1512.08029 [gr-qc]].
%
\bibitem{jusufi}
K.~Jusufi, F.~S.~N.~Lobo, E.~N.~Saridakis and D.~Singleton,
Eur. Phys. J. C \textbf{86}, no.3, 249 (2026)
[arXiv:2512.05022 [gr-qc]].
\bibitem{poplawski}
N.~J.~Poplawski,
Phys. Lett. B \textbf{687}, 110-113 (2010)
[arXiv:0902.1994 [gr-qc]].
\bibitem{koiran}
P.~Koiran,
Int. J. Mod. Phys. D \textbf{30}, no.15, 2150106 (2021)
[arXiv:2110.05938 [gr-qc]].
\bibitem{Hayward} S.~A.~Hayward,
\emph{General laws of black-hole dynamics},
Phys.\ Rev.\ D \textbf{49} (1994) 6467 [gr-qc/9303006].
\bibitem{Bekenstein} J.~D.~Bekenstein,
\emph{Black holes and entropy},
Phys.\ Rev.\ D \textbf{7} (1973) 2333.
\bibitem{Hawking} S.~W.~Hawking,
\emph{Particle creation by black holes},
Commun.\ Math.\ Phys.\ \textbf{43} (1975) 199.
\bibitem{landau}
L.D. Landau and E.M. Lifshitz, Statistical Physics (Pergamon, Oxford, 1993) p. 187.
\bibitem{Birmingham} D.~Birmingham,
\emph{Topological black holes in anti-de Sitter space},
Class.\ Quant.\ Grav.\ \textbf{16} (1999) 1197 [hep-th/9808032].
\bibitem{CHM} H.~Casini, M.~Huerta and R.~C.~Myers,
\emph{Towards a derivation of holographic entanglement entropy},
JHEP \textbf{05} (2011) 036 [arXiv:1102.0440].
\bibitem{wald}
R.~M.~Wald, General Relativity, (The University of Chicago Press,  Chicago, 1984)
\bibitem{jacobson}
T.~Jacobson and G.~Kang,
Class. Quant. Grav. \textbf{10}, L201-L206 (1993)
[arXiv:gr-qc/9307002 [gr-qc]].
\bibitem{HRT} V.~E.~Hubeny, M.~Rangamani and T.~Takayanagi,
JHEP \textbf{0707} (2007) 062 [arXiv:0705.0016].
%
\bibitem{Hubeny} V.~E.~Hubeny,
JHEP \textbf{1207} (2012) 093 [arXiv:1203.1044].
\bibitem{Bj} J.~D.~Bjorken,
Phys.\ Rev.\ D \textbf{27} (1983) 140.
%
\bibitem{Pedraza} J.~F.~Pedraza,
Phys.\ Rev.\ D \textbf{90} (2014) 046010 [arXiv:1405.1724].

\end{thebibliography}
\end{document}